\documentclass[
  reprint,
  superscriptaddress,
  preprintnumbers,
  amsmath,amssymb,
  aps,
  prl,
  nobalancelastpage
]{revtex4-2}

\usepackage{graphicx}
\usepackage{bm}
\usepackage{xcolor}
\usepackage{physics}
\usepackage{orcidlink}
\usepackage{tikz}
\usetikzlibrary{fit,calc,backgrounds,arrows.meta,positioning}
\usepackage{subcaption}

\definecolor{sitefront}{HTML}{DF9E2E}   
\definecolor{siteback} {HTML}{F7E8C6}   
\definecolor{edgefront}{HTML}{8A5E1C}   
\definecolor{edgeback} {HTML}{E2D0A6}   
\definecolor{bondfront}{HTML}{4A464E}   
\definecolor{bondback} {HTML}{D3CDD3}   
\definecolor{siteA}    {HTML}{463149}   
\definecolor{siteB}    {HTML}{CF9C51}   
\definecolor{latbond}  {HTML}{C6BEC4}
\definecolor{pbcbond}  {HTML}{9E959C}

\providecommand{\cbond}[6]{%
  \draw[bondfront!#5!bondback, line width=#6pt, line cap=round]
        (#1,#2) -- (#3,#4);}
\providecommand{\csite}[4]{%
  \draw[fill=sitefront!#3!siteback, draw=edgefront!#3!edgeback,
        line width=0.35pt] (#1,#2) circle (#4cm);}
\providecommand{\lbond}[4]{\draw[latbond, line width=3.2pt, line cap=round] (#1,#2) -- (#3,#4);}
\providecommand{\pbond}[4]{\draw[pbcbond, line width=1.5pt, line cap=round,
                                 dash pattern=on 5pt off 4pt] (#1,#2) -- (#3,#4);}
\providecommand{\lsite}[3]{\draw[fill=#3, draw=#3!70!black, line width=0.6pt]
                                (#1,#2) circle (0.26cm);}

\newcommand{\hiskp}{Helmholtz Institute for Radiation and Nuclear Physics (HISKP), University of Bonn, Bonn, Germany}
\newcommand{\tra}{Transdisciplinary Research Area (TRA) Matter, University of Bonn, Bonn, Germany}
\newcommand{\ztwo}{\ensuremath{\mathbb{Z}_2}}
\newcommand{\ESS}{\mathrm{ESS}}
\newcommand{\Nparams}{N_\mathrm{params}}

\begin{document}

\title{Scaling of Symmetry-Informed Autoregressive Neural Networks for the Low-Temperature Doped Hubbard Model}

\author{Janik Kreit\orcidlink{0009-0000-2454-2339}}\email{jkreit@uni-bonn.de}
    \affiliation{\tra}
    \affiliation{\hiskp}
\author{Dominic Schuh\orcidlink{0000-0003-0866-1404}}\email{schuh@hiskp.uni-bonn.de}
    \affiliation{\tra}
    \affiliation{\hiskp}
\author{Lena Funcke\orcidlink{0000-0001-5022-9506}}\email{lfuncke@uni-bonn.de}
    \affiliation{\tra}
    \affiliation{\hiskp}

\date{\today}

\begin{abstract}
\noindent
We construct an autoregressive neural network for the discrete auxiliary-field formulation of the doped Hubbard model that exploits the symmetries of the underlying action. For the first time with generative models, we compute the charge at inverse temperatures up to $\beta=100$ on lattices with $24\,000$ spacetime sites. Although the symmetries improve the number of training steps from $\mathcal{O}(N_x^{3.95(12)})$ to $\mathcal{O}(N_x^{1.73(4)})$, the effective sample size saturates with the number of network parameters at low temperatures, which we identify as the principal obstacle to larger-scale simulations.
\end{abstract}

\maketitle

\emph{Introduction}.---Systems of strongly correlated electrons lie at the center of quantum many-body physics, and the Hubbard model~\cite{hubbard} has become the most widely used framework for studying them~\cite{Arovas_2022}. Despite its simplicity, it encodes the competition between electron kinetic energy and on-site interactions, which gives rise to a wide range of phenomena, including Mott insulating behavior~\cite{NFMott_1970}, magnetism, and superconductivity~\cite{Qin:2021thl,PhysRevX.13.011007,doi:10.1126/science.adh7691}.

While perturbative approaches remain valuable at weak coupling~\cite{Razmadze2024-mi}, the strongly correlated regime requires non-perturbative methods, broadly divided into Hamiltonian- and action-based approaches.
The latter build on a finite-temperature formulation with bosonic auxiliary fields, which is then sampled by Monte Carlo (MC) methods, most prominently determinant quantum Monte Carlo (DQMC)~\cite{Xu_2024,bss,PhysRevB.31.4403,PhysRevB.40.506}, typically with discrete auxiliary fields, and hybrid Monte Carlo (HMC)~\cite{Ostmeyer2020-od,Ostmeyer2024-ml,Sinilkov2025-xb,Rodekamp2025-wm,PhysRevB.98.235129,Beyl:2017kwp,Smith_2014,Ulybyshev_2013}, which operates on continuous ones. Although both approaches have shown great success in simulating the Hubbard model, long autocorrelation times, ergodicity problems~\cite{Wynen:2018ryx,temmen2024overcomingergodicityproblemshybrid,Temmen:2025efz}, and the sign problem that emerges away from half filling or on non-bipartite lattices~\cite{Loh:1990zz,Troyer:2004ge} have limited progress in several physically interesting regimes.

In the action-based formulation, generative models have recently emerged as a complementary strategy to traditional Markov-chain-Monte-Carlo-based methods~\cite{nfreview,kobyzev2020normalizing,PhysRevD.100.034515,cranmer2023advances}. Once trained, configurations are produced independently and in parallel, thereby avoiding autocorrelation altogether. Moreover, exact likelihood evaluation enables reweighting methods and thus allows for an asymptotically unbiased estimator~\cite{PhysRevE.101.023304}. We emphasize that such generative samplers do not, by themselves, alleviate the sign problem, nor do they currently outperform established MC methods in terms of computational cost.
\begin{figure}[t]
  \centering
  \begin{subfigure}[b]{0.36\columnwidth}
    \centering
    \resizebox{\linewidth}{!}{
%
\begin{tikzpicture}
  \lbond{1.250}{0.000}{0.625}{1.083}
  \lbond{0.625}{1.083}{-0.625}{1.083}
  \lbond{-0.625}{1.083}{-1.250}{0.000}
  \lbond{-1.250}{0.000}{-0.625}{-1.083}
  \lbond{-0.625}{-1.083}{0.625}{-1.083}
  \lbond{0.625}{-1.083}{1.250}{0.000}
  \lbond{-1.250}{0.000}{-2.500}{0.000}
  \lbond{1.250}{0.000}{2.500}{0.000}
  \pbond{-2.500}{0.000}{0.625}{1.083}
  \pbond{-2.500}{0.000}{0.625}{-1.083}
  \pbond{2.500}{0.000}{-0.625}{1.083}
  \pbond{2.500}{0.000}{-0.625}{-1.083}
  \lsite{1.250}{0.000}{siteA}
  \lsite{-0.625}{1.083}{siteA}
  \lsite{-0.625}{-1.083}{siteA}
  \lsite{-2.500}{0.000}{siteA}
  \lsite{0.625}{1.083}{siteB}
  \lsite{-1.250}{0.000}{siteB}
  \lsite{0.625}{-1.083}{siteB}
  \lsite{2.500}{0.000}{siteB}
\end{tikzpicture}}
    \caption{8 sites}\label{fig:honeycomb}
  \end{subfigure}\hfill
  \begin{subfigure}[b]{0.28\columnwidth}
    \centering
    \resizebox{\linewidth}{!}{
%
\begin{tikzpicture}
  \cbond{-0.304}{-0.299}{-0.564}{-0.206}{0}{0.90}
  \cbond{-0.716}{-0.342}{-0.564}{-0.206}{3}{0.93}
  \cbond{-0.564}{0.062}{-0.564}{-0.206}{1}{0.91}
  \csite{-0.564}{-0.206}{0}{0.085}
  \cbond{-0.044}{-0.392}{-0.304}{-0.299}{1}{0.91}
  \cbond{0.216}{-0.484}{-0.044}{-0.392}{2}{0.92}
  \cbond{0.476}{-0.577}{0.484}{-0.771}{6}{0.96}
  \cbond{0.476}{-0.577}{0.216}{-0.484}{2}{0.92}
  \cbond{0.476}{-0.577}{0.637}{-0.367}{4}{0.94}
  \csite{0.476}{-0.577}{2}{0.086}
  \cbond{-0.564}{0.330}{-0.564}{0.062}{4}{0.94}
  \cbond{-0.564}{0.598}{-0.564}{0.330}{6}{0.96}
  \cbond{0.637}{-0.367}{0.797}{-0.156}{7}{0.97}
  \cbond{0.797}{-0.156}{0.958}{0.055}{9}{0.99}
  \cbond{-0.716}{0.896}{-0.564}{0.866}{14}{1.04}
  \cbond{-0.564}{0.866}{-0.564}{0.598}{8}{0.98}
  \cbond{-0.564}{0.866}{-0.304}{0.939}{11}{1.01}
  \csite{-0.564}{0.866}{10}{0.091}
  \cbond{-0.869}{-0.478}{-0.716}{-0.342}{10}{1.00}
  \cbond{-0.304}{0.939}{-0.044}{1.012}{13}{1.03}
  \cbond{0.484}{-0.771}{0.493}{-0.964}{13}{1.03}
  \cbond{0.958}{0.055}{1.119}{0.266}{12}{1.02}
  \cbond{1.227}{0.203}{1.119}{0.266}{18}{1.08}
  \cbond{1.119}{0.266}{0.958}{0.489}{14}{1.04}
  \csite{1.119}{0.266}{14}{0.093}
  \cbond{-0.044}{1.012}{0.216}{1.085}{15}{1.05}
  \cbond{0.958}{0.489}{0.797}{0.712}{15}{1.05}
  \cbond{-1.021}{-0.614}{-0.869}{-0.478}{16}{1.06}
  \cbond{0.797}{0.712}{0.637}{0.935}{16}{1.06}
  \cbond{0.216}{1.085}{0.476}{1.158}{17}{1.07}
  \cbond{0.484}{1.233}{0.476}{1.158}{23}{1.13}
  \cbond{0.637}{0.935}{0.476}{1.158}{17}{1.07}
  \csite{0.476}{1.158}{18}{0.096}
  \cbond{0.493}{-0.964}{0.501}{-1.157}{20}{1.10}
  \cbond{-0.869}{0.926}{-0.716}{0.896}{22}{1.12}
  \cbond{-1.007}{-0.927}{-1.173}{-0.750}{28}{1.18}
  \cbond{-1.268}{-0.566}{-1.173}{-0.750}{29}{1.19}
  \cbond{-1.173}{-0.750}{-1.021}{-0.614}{23}{1.13}
  \csite{-1.173}{-0.750}{26}{0.101}
  \cbond{1.334}{0.140}{1.227}{0.203}{27}{1.17}
  \cbond{-1.021}{0.956}{-0.869}{0.926}{30}{1.20}
  \cbond{0.676}{-1.259}{0.510}{-1.350}{34}{1.24}
  \cbond{0.501}{-1.157}{0.510}{-1.350}{27}{1.17}
  \cbond{0.255}{-1.377}{0.510}{-1.350}{32}{1.22}
  \csite{0.510}{-1.350}{30}{0.103}
  \cbond{0.493}{1.307}{0.484}{1.233}{32}{1.22}
  \cbond{-0.842}{-1.103}{-1.007}{-0.927}{33}{1.23}
  \cbond{1.442}{0.077}{1.334}{0.140}{35}{1.25}
  \cbond{0.000}{-1.404}{0.255}{-1.377}{36}{1.26}
  \cbond{-1.362}{-0.382}{-1.268}{-0.566}{36}{1.26}
  \cbond{-0.676}{-1.280}{-0.842}{-1.103}{38}{1.28}
  \cbond{-0.255}{-1.430}{0.000}{-1.404}{39}{1.29}
  \cbond{0.842}{-1.168}{0.676}{-1.259}{41}{1.31}
  \cbond{0.501}{1.382}{0.493}{1.307}{41}{1.31}
  \cbond{-1.173}{0.985}{-1.268}{0.736}{43}{1.33}
  \cbond{-1.173}{0.985}{-1.021}{0.956}{38}{1.28}
  \cbond{-1.173}{0.985}{-1.007}{1.077}{45}{1.35}
  \csite{-1.173}{0.985}{42}{0.110}
  \cbond{-1.456}{-0.198}{-1.362}{-0.382}{42}{1.32}
  \cbond{-0.510}{-1.457}{-0.676}{-1.280}{42}{1.32}
  \cbond{-0.510}{-1.457}{-0.501}{-1.382}{49}{1.39}
  \cbond{-0.510}{-1.457}{-0.255}{-1.430}{43}{1.33}
  \csite{-0.510}{-1.457}{45}{0.112}
  \cbond{-1.268}{0.736}{-1.362}{0.486}{45}{1.35}
  \cbond{1.007}{-1.077}{0.842}{-1.168}{48}{1.38}
  \cbond{-1.362}{0.486}{-1.456}{0.236}{48}{1.38}
  \cbond{1.456}{-0.236}{1.550}{0.013}{49}{1.39}
  \cbond{1.550}{0.013}{1.442}{0.077}{44}{1.34}
  \cbond{1.550}{0.013}{1.456}{0.198}{51}{1.41}
  \csite{1.550}{0.013}{48}{0.114}
  \cbond{-1.456}{0.236}{-1.550}{-0.013}{51}{1.41}
  \cbond{-1.550}{-0.013}{-1.456}{-0.198}{49}{1.39}
  \cbond{-1.550}{-0.013}{-1.442}{-0.077}{56}{1.46}
  \csite{-1.550}{-0.013}{52}{0.116}
  \cbond{1.362}{-0.486}{1.456}{-0.236}{52}{1.42}
  \cbond{-1.007}{1.077}{-0.842}{1.168}{52}{1.42}
  \cbond{1.268}{-0.736}{1.362}{-0.486}{55}{1.45}
  \cbond{0.510}{1.457}{0.255}{1.430}{57}{1.47}
  \cbond{0.510}{1.457}{0.501}{1.382}{51}{1.41}
  \cbond{0.510}{1.457}{0.676}{1.280}{58}{1.48}
  \csite{0.510}{1.457}{55}{0.118}
  \cbond{1.456}{0.198}{1.362}{0.382}{58}{1.48}
  \cbond{1.173}{-0.985}{1.268}{-0.736}{57}{1.47}
  \cbond{1.173}{-0.985}{1.021}{-0.956}{62}{1.52}
  \cbond{1.173}{-0.985}{1.007}{-1.077}{55}{1.45}
  \csite{1.173}{-0.985}{58}{0.120}
  \cbond{-0.501}{-1.382}{-0.493}{-1.307}{59}{1.49}
  \cbond{-0.842}{1.168}{-0.676}{1.259}{59}{1.49}
  \cbond{0.255}{1.430}{0.000}{1.404}{61}{1.51}
  \cbond{0.676}{1.280}{0.842}{1.103}{62}{1.52}
  \cbond{1.362}{0.382}{1.268}{0.566}{64}{1.54}
  \cbond{0.000}{1.404}{-0.255}{1.377}{64}{1.54}
  \cbond{-1.442}{-0.077}{-1.334}{-0.140}{65}{1.55}
  \cbond{0.842}{1.103}{1.007}{0.927}{67}{1.57}
  \cbond{-0.493}{-1.307}{-0.484}{-1.233}{68}{1.58}
  \cbond{-0.676}{1.259}{-0.510}{1.350}{66}{1.56}
  \cbond{-0.501}{1.157}{-0.510}{1.350}{73}{1.63}
  \cbond{-0.255}{1.377}{-0.510}{1.350}{68}{1.58}
  \csite{-0.510}{1.350}{70}{0.127}
  \cbond{1.021}{-0.956}{0.869}{-0.926}{70}{1.60}
  \cbond{-1.334}{-0.140}{-1.227}{-0.203}{73}{1.63}
  \cbond{1.021}{0.614}{1.173}{0.750}{77}{1.67}
  \cbond{1.268}{0.566}{1.173}{0.750}{71}{1.61}
  \cbond{1.007}{0.927}{1.173}{0.750}{72}{1.62}
  \csite{1.173}{0.750}{74}{0.129}
  \cbond{0.869}{-0.926}{0.716}{-0.896}{78}{1.68}
  \cbond{-0.493}{0.964}{-0.501}{1.157}{80}{1.70}
  \cbond{-0.484}{-1.233}{-0.476}{-1.158}{77}{1.67}
  \cbond{-0.476}{-1.158}{-0.216}{-1.085}{83}{1.73}
  \cbond{-0.476}{-1.158}{-0.637}{-0.935}{83}{1.73}
  \csite{-0.476}{-1.158}{82}{0.134}
  \cbond{-0.637}{-0.935}{-0.797}{-0.712}{84}{1.74}
  \cbond{0.869}{0.478}{1.021}{0.614}{84}{1.74}
  \cbond{-0.797}{-0.712}{-0.958}{-0.489}{85}{1.75}
  \cbond{-0.216}{-1.085}{0.044}{-1.012}{85}{1.75}
  \cbond{-0.958}{-0.055}{-1.119}{-0.266}{88}{1.78}
  \cbond{-1.227}{-0.203}{-1.119}{-0.266}{82}{1.72}
  \cbond{-0.958}{-0.489}{-1.119}{-0.266}{86}{1.76}
  \csite{-1.119}{-0.266}{86}{0.137}
  \cbond{-0.484}{0.771}{-0.493}{0.964}{87}{1.77}
  \cbond{0.044}{-1.012}{0.304}{-0.939}{87}{1.77}
  \cbond{0.716}{0.342}{0.869}{0.478}{90}{1.80}
  \cbond{0.716}{-0.896}{0.564}{-0.866}{86}{1.76}
  \cbond{0.564}{-0.598}{0.564}{-0.866}{92}{1.82}
  \cbond{0.304}{-0.939}{0.564}{-0.866}{89}{1.79}
  \csite{0.564}{-0.866}{90}{0.139}
  \cbond{-0.797}{0.156}{-0.958}{-0.055}{91}{1.81}
  \cbond{-0.637}{0.367}{-0.797}{0.156}{93}{1.83}
  \cbond{0.564}{-0.330}{0.564}{-0.598}{94}{1.84}
  \cbond{0.564}{-0.062}{0.564}{-0.330}{96}{1.86}
  \cbond{-0.476}{0.577}{-0.216}{0.484}{98}{1.88}
  \cbond{-0.476}{0.577}{-0.637}{0.367}{96}{1.86}
  \cbond{-0.476}{0.577}{-0.484}{0.771}{94}{1.84}
  \csite{-0.476}{0.577}{98}{0.144}
  \cbond{-0.216}{0.484}{0.044}{0.392}{98}{1.88}
  \cbond{0.044}{0.392}{0.304}{0.299}{99}{1.89}
  \cbond{0.304}{0.299}{0.564}{0.206}{100}{1.90}
  \cbond{0.564}{0.206}{0.564}{-0.062}{99}{1.89}
  \cbond{0.564}{0.206}{0.716}{0.342}{97}{1.87}
  \csite{0.564}{0.206}{100}{0.145}
\end{tikzpicture}}
    \caption{C$_{20}$}\label{fig:c20}
  \end{subfigure}\hfill
  \begin{subfigure}[b]{0.32\columnwidth}
    \centering
    \resizebox{\linewidth}{!}{\input{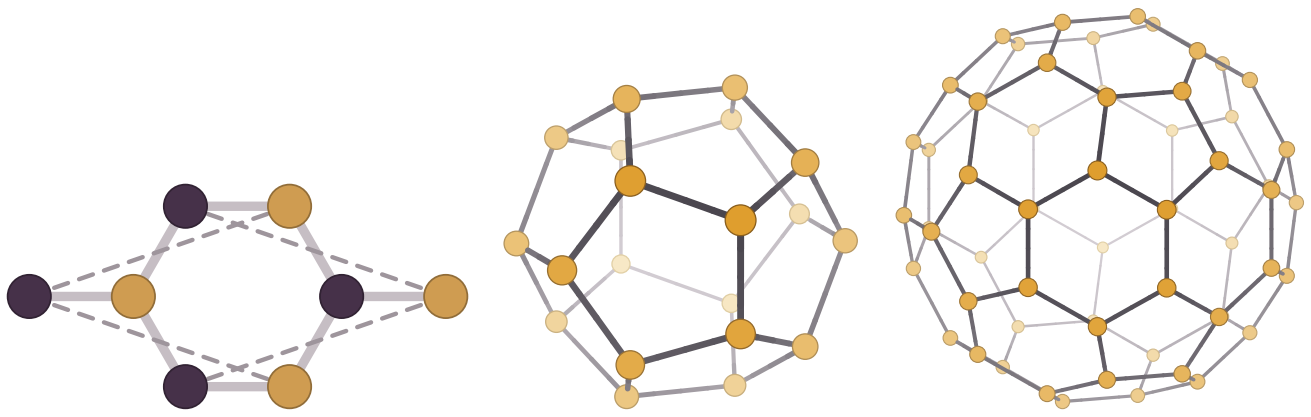}}
    \caption{C$_{60}$}\label{fig:c60}
  \end{subfigure}
  \caption{(a) Eight-site hexagonal lattice, (b) C$_{20}$ fullerene, and (c) C$_{60}$ fullerene. Solid lines show bonds while dashed lines are the periodic bonds. Two colors are used to indicate bipartite structure.}
  \label{fig:lattices}
\end{figure}

In this work, we build on recent applications of generative models to the Hubbard model~\cite{kreit2026scalablenormalizingflowshubbard,Schuh2025-ef,Schuh:2025gks,sesamo,schuh2026tacklingsignproblemdoped} and extend this approach to the discrete auxiliary-field formulation. We introduce an autoregressive neural network that incorporates the lattice and \ztwo{} symmetries of the Hubbard action and apply it to an eight-site hexagonal lattice as well as the C$_{20}$ and C$_{60}$ fullerenes shown in Fig.~\ref{fig:lattices}. We characterize how the model scales toward larger volumes and lower temperatures, and compute the charge at finite chemical potential up to inverse temperatures of $\beta = 100$.

The remainder of this paper is organized as follows. After introducing the Hubbard model with discrete auxiliary fields, we present our symmetry-informed generative model, discuss the results and scaling behavior, and conclude.

\emph{Hubbard model with discrete fields}.---
The Hubbard model describes electrons hopping between nearest-neighbor sites of a fixed lattice, subject to a repulsive on-site Coulomb interaction. Neglecting lattice vibrations and higher orbital excitations, its Hamiltonian in the spin basis reads
\begin{equation}\label{eqn:hubbard}
    H = -\kappa\sum_{\langle x,y \rangle,\sigma} a_{x,\sigma}^\dagger a_{y,\sigma} - \frac{U}{2} \sum_x \left( n_{x,\uparrow}-n_{x,\downarrow} \right)^2
    - \mu \sum_x  q_x \, ,
\end{equation}
where $\kappa$ is the hopping parameter, $\langle x,y \rangle$ indicates nearest neighbors, $U$ the on-site interaction, and $\mu$ the chemical potential. Here, $a_{x,\sigma}^\dagger \, (a_{x,\sigma})$ denotes the creation (annihilation) operator for an electron at site $x$ with spin $\sigma \in \{ \uparrow, \downarrow \}$, $n_{x, \sigma} = a_{x,\sigma}^\dagger a_{x,\sigma}$ is the corresponding number operator, and $q_x = \sum_{\sigma} n_{x,\sigma}$ is the net charge at site $x$. Throughout this work we set $\kappa = 1$.

Since the Hilbert space grows exponentially with the number of spatial sites $N_x$, this formulation is unwieldy in practice, and exact solutions remain restricted to small, proof-of-concept lattices. We therefore recast this theory into an auxiliary-field description by expressing observables as expectation values with respect to a Boltzmann weight that allows for a probabilistic interpretation and thus the application of MC-based methods. To this end, we first apply a Suzuki--Trotter decomposition~\cite{trotter1959product,10.1143/PTP.56.1454}, after which  the quartic fermion interaction term must be decoupled with a Hubbard--Stratonovich (HS) transformation~\cite{Hubbard:1959ub}, introducing bosonic auxiliary fields. After integrating out the fermionic degrees of freedom, observables can be rewritten in terms of bosonic fields $\phi$.

To date, generative samplers for the Hubbard model have exclusively used the \textit{continuous} HS transformation~\cite{Wynen:2018ryx}, sampling the auxiliary fields with normalizing flows~\cite{kreit2026scalablenormalizingflowshubbard,Schuh2025-ef,Schuh:2025gks,sesamo,schuh2026tacklingsignproblemdoped}.
In this work, however, we adopt the alternative \textit{discrete} HS transformation~\cite{PhysRevB.28.4059}
\begin{align}\label{eq:disc_hs_identity}
    \begin{aligned}
        2\exp\left[-\tilde{U} n_{x,\uparrow}n_{x,\downarrow}\right]
        = \sum_{\phi_{xt}=\pm 1} 
        &\exp \big[2a\,\phi_{xt}(n_{x,\uparrow}-n_{x,\downarrow}) \\
        &- \frac{\tilde{U}}{2}(n_{x,\uparrow}+n_{x,\downarrow})\big] \,,
    \end{aligned}
\end{align}
where the auxiliary field $\phi$ takes discrete values \mbox{$\phi \in \{ -1,1\}^{|\Lambda|}$} on the spacetime lattice $\Lambda$ with $|\Lambda| = N_x N_t$ sites and $N_t$ time slices. We further introduce the dimensionless parameters $\tilde{U}=U\delta$, $\tilde{\kappa}=\kappa\delta$, and $\tilde{\mu}=\mu\delta$, where $\delta = \beta / N_t$ is the temporal lattice spacing and $\beta$ the inverse temperature, as well as the scaling factor $a=\mathrm{arctanh} \left[ \tanh^{1/2} (\tilde U / 4 ) \right]$. With this, the sign-quenched action is given by \cite{schuh2026tacklingsignproblemdoped}
\begin{equation}\label{eq:discrete_action_quenched}
    S_q[\phi] = - \ln \left| \det \left( M[2a \phi | \tilde \kappa, \tilde \mu] M[-2a\phi | \tilde \kappa, \tilde \mu] \right) \right| \,.
\end{equation}
Here, $M$ denotes the fermion matrix in the exponential discretization~\cite{Wynen:2018ryx,Ostmeyer2020-od}
\begin{equation}\label{eqn:matel}
    M[\phi|\tilde{\kappa}, \tilde{\mu}]_{x't',xt} = \delta_{x'x} \delta_{t' t} - [e^h]_{x'x} e^{\phi_{xt} + \tilde{\mu}} \mathcal{B}_{t'} \delta_{t',t+1}\,,
\end{equation}
with the hopping matrix $h_{x'x} = \tilde{\kappa}$ for nearest neighbors $x',x$ and zero otherwise, and the antiperiodic boundary factor $\mathcal{B}_{t'} = -1$ for $t' = 0$ and $+1$ otherwise.

Away from half-filling or on non-bipartite lattices, the Boltzmann distribution of the Hubbard model is no longer strictly positive, as the action acquires a complex phase and the theory exhibits a sign problem~\cite{Loh:1990zz,Troyer:2004ge,Iglovikov_2015,BERGER20211}. In the spin basis, this phase is restricted to $0$ or $\pi$, so that it reduces to a \textit{literal} sign. Following Ref.~\cite{schuh2026tacklingsignproblemdoped}, we therefore simulate the sign-quenched theory of Eq.~\eqref{eq:discrete_action_quenched} and recover the target theory by reweighting the observables,

\begin{equation}
\label{eq:sign_reweighting}
    \langle \mathcal{O} \rangle_p = \frac{\int \mathcal{D} \phi \; w_p(\phi) \mathcal{O}(\phi)}{\int \mathcal{D} \phi \; w_p(\phi)} = \frac{\left\langle \frac{w_p}{w_q} \cdot \mathcal{O} \right\rangle_q}{\left\langle \frac{w_p}{w_q} \right\rangle_q}\,,
\end{equation}
where $w_p$ and $w_q$ denote the weights of the target and the sign-quenched theory, respectively. The denominator of this expression is also known as the \textit{average sign} 
\begin{align}
\label{eq:average_sign}
    |\langle \Sigma \rangle| = \left| \left\langle \frac{w_p}{w_q} \right\rangle_q \right|\,,
\end{align}
with $\Sigma = w_p/w_q = \pm 1$ the sign of a configuration. Its absolute value $|\langle \Sigma \rangle|$ quantifies the severity of the sign problem, with \mbox{$|\langle \Sigma \rangle| \rightarrow 0$} indicating the worst case.

Discrete HS transformations can yield a larger average sign than the continuous version used in previous generative approaches~\cite{PhysRevE.107.055301,schuh_thesis}, which directly motivates our choice of discrete degrees of freedom.

\emph{Symmetry-informed autoregressive neural network}.---We now construct a generative model $g_\theta: z \to \phi$ with neural network parameters $\theta$ that produces discrete configurations $\phi \in \mathbb{D}^{|\Lambda|}$, with $\mathbb{D} \equiv \{-1, 1\}$, and admits exact evaluation of the log-likelihood $\log q_\theta(\phi)$~\cite{PhysRevLett.122.080602,oord2016pixelrecurrentneuralnetworks,NIPS2016_b1301141,Ibarra_Garc_a_Padilla_2025}. The starting point is a prior configuration $z$ that vanishes everywhere, i.e., $z_{xt} = 0 \; \forall\, (x,t) \in \Lambda$. Intermediate configurations therefore take values in $\mathbb{D}_0 \equiv \{-1,0,1\}$ and a vanishing component thus marks a site that has not yet been sampled, such that only the output $\phi \equiv z_L$ lies in $\mathbb{D}^{|\Lambda|}$.
The sampler $g_\theta$ consists of $L = N_x N_t$ layers $g_l$ composed in a chain, $g_\theta = g_{L-1,\theta} \circ \dots \circ g_{1,\theta} \circ g_{0,\theta}$. A single layer $g_{l,\theta}: z_{l} \to z_{l+1}$ is given by
\begin{equation}
\label{eq:coupling_symmetry}
    g_{l,\theta} = T_l^{-1} f_\theta T_l \,,
\end{equation}
where $T_l$ is a symmetry transformation of the lattice that moves the site updated in layer $l$ to the origin $(x,t)=(0,0)$, as detailed below. This allows the same map $f_\theta$, and thus the same parameters $\theta$, to be used in all layers. Denoting the transformed configurations by $\tilde z_l \equiv T_l z_l$ and $\tilde z_{l+1} \equiv T_l z_{l+1}$, the map $f_\theta: \tilde z_l \to \tilde z_{l+1}$ resamples only the component at the origin,
\begin{align}
\label{eq:f_theta}
    \tilde z^0_{l+1} &\sim 2\operatorname{Bernoulli} (n_\theta( \tilde{z}_l^{\neq 0} )) - 1 \,,  \nonumber \\
    \tilde z^{\neq 0}_{l+1} &= \tilde{z}_l^{\neq 0} \,,
\end{align}
where \mbox{$\tilde{z}_{l+1}^0 \equiv \tilde{z}_{l+1}(x=0,t=0) \in \mathbb{D}$} is sampled and \mbox{$\tilde{z}^{\neq 0}_{l+1} \equiv \{ \tilde{z}_{l+1}(x,t) | x \neq 0 \vee t \neq 0 \} \in \mathbb{D}_0^{|\Lambda| - 1}$} is left unchanged. Here, $n_\theta: \mathbb{D}_0^{|\Lambda| - 1} \rightarrow (0,1)$ is a feed-forward neural network. The probability after each layer is given by
\begin{equation}
\label{eq:layer_prob}
    q_\theta(\tilde z_{l+1}^0 | \tilde z_l^{\neq 0}) = \begin{cases}
        1 - n_\theta( \tilde z_l^{\neq 0}  )  &\text{if } \tilde z_{l+1}^0 = -1 \\
        \;\;\;  n_\theta( \tilde z_l^{\neq 0} ) &\text{if } \tilde z_{l+1}^0 = +1 \,.
    \end{cases}
\end{equation}
Summing up the log-probabilities of all layers yields the log-density of the final configuration $\phi \equiv z_L$,
\begin{equation}
    \log q_\theta(\phi) = \sum_{l=0}^{L-1} \log q_\theta(\tilde z_{l+1}^0 | \tilde z_l^{\neq 0}) \,.
\end{equation}
To train the generative model, we use the score-function estimator~\cite{schulman2016gradientestimationusingstochastic} for the reverse Kullback--Leibler (KL) divergence~\cite{kullback1951information,PhysRevE.101.023304,Nicoli:2021inv}, according to
\begin{equation}
\label{eq:self_reg_kl}
\frac{\partial}{\partial \theta} \mathrm{KL}(q_\theta\|p_q) = \mathbb{E}_{\phi \sim q_\theta} \Big[ \left( \log q_\theta(\phi) + S_q[\phi] \right) \cdot \frac{\partial}{\partial \theta} \log q_\theta(\phi) \Big] \,,
\end{equation}
where $p_q \propto e^{-S_q}$ is the sign-quenched target probability.

\begin{figure}
\centering
\definecolor{cellbg}{HTML}{DEDEDE}
\definecolor{plusc}{HTML}{BE3A2B}
\definecolor{minusc}{HTML}{17868A}
\definecolor{hlc}{HTML}{A8A8A8}     
\newcommand{\steparrow}[2]{
  \draw[arr] ({#1*\dx+1.7},\ymid) -- ({(#1+1)*\dx-0.7},\ymid);
  \node[lab, above] at ({#1*\dx+\dx/2+0.5},\ymid) {#2};}
\begin{tikzpicture}[
  x=0.52cm, y=-0.52cm,                     
  cell/.style  = {rounded corners=1.5pt, draw=black!25, fill=cellbg,
                  minimum size=0.40cm, inner sep=0pt,
                  font=\scriptsize\bfseries, text=black!35},
  plus/.style  = {cell, fill=plusc,  draw=plusc!60!black,  text=white},
  minus/.style = {cell, fill=minusc, draw=minusc!60!black, text=white},
  band/.style  = {fill=hlc},
  frame/.style = {rounded corners=2.5pt, fill=hlc, inner sep=1.5pt},
  arr/.style   = {-{Stealth[length=1.9mm,width=1.9mm]}, line width=0.7pt,
                  draw=black!70},
  lab/.style   = {font=\scriptsize, text=black!85, inner sep=1.5pt},
]
\def\Nx{1}\def\Nt{3}\def\dx{4.5}\def\pad{0.16}\def\ymid{1.5}
\foreach \x in {0,...,\Nx}{\foreach \t in {0,...,\Nt}{
  \node[cell] (A-\x-\t) at (\x,\t) {0};}}
\node[plus] at (A-0-0) {$+$};
\begin{scope}[shift={(\dx,0)}]
  \foreach \x in {0,...,\Nx}{\foreach \t in {0,...,\Nt}{
    \node[cell] (B-\x-\t) at (\x,\t) {0};}}
  \node[plus] at (B-0-\Nt) {$+$};
\end{scope}
\begin{pgfonlayer}{background}          
  \begin{scope}[shift={(\dx,0)}]
    \pgfmathsetmacro{\hc}{0.40/0.52/2}    
    \path[band, rounded corners=2pt]
         (0.5,               {-\hc-\pad})
      -- ({\Nx+\hc+\pad},    {-\hc-\pad})
      -- ({\Nx+\hc+\pad},    {\Nt+\hc+\pad})
      -- ({-\hc-\pad},       {\Nt+\hc+\pad})
      -- ({-\hc-\pad},       0.5)
      -- (0.5,               0.5) -- cycle;
  \end{scope}
\end{pgfonlayer}
\node[lab, left] at ({\dx-0.55},{\Nt-0.5}) {$\tilde z_1^{\neq 0}$};
\begin{scope}[shift={(2*\dx,0)}]
  \foreach \x in {0,...,\Nx}{\foreach \t in {0,...,\Nt}{
    \node[cell] (C-\x-\t) at (\x,\t) {0};}}
  \node[minus] at (C-0-0) {$-$};
  \node[plus]  at (C-0-\Nt) {$+$};
\end{scope}
\begin{pgfonlayer}{background}
  \node[frame, fit=(C-0-0)] {};
\end{pgfonlayer}
\node[lab, left] at ({2*\dx-0.55},0) {$\tilde z_2^0$};
\begin{scope}[shift={(3*\dx,0)}]
  \foreach \x in {0,...,\Nx}{\foreach \t in {0,...,\Nt}{
    \node[cell] (D-\x-\t) at (\x,\t) {0};}}
  \node[plus]  at (D-0-0) {$+$};
  \node[minus] at (D-0-1) {$-$};
\end{scope}
\steparrow{0}{$T_1$}
\steparrow{1}{$f_\theta$}
\steparrow{2}{$T_1^{-1}$}
\end{tikzpicture}
\caption{\label{fig:symmetry_layer} Layer $g_{1,\theta} = T_1^{-1} f_\theta T_1$ on an
$N_x \times N_t = 2 \times 4$ lattice (columns: spatial sites, rows: time slices, red: previously sampled, teal: newly sampled, 0: not yet sampled). $T_1$ shifts the site to be sampled to the origin at the top left, where $f_\theta$ draws $\tilde z_2^0$ conditioned on the shaded components $\tilde z_1^{\neq 0}$, see Eq.~\eqref{eq:f_theta}; $T_1^{-1}$ shifts the lattice back.}
\end{figure}
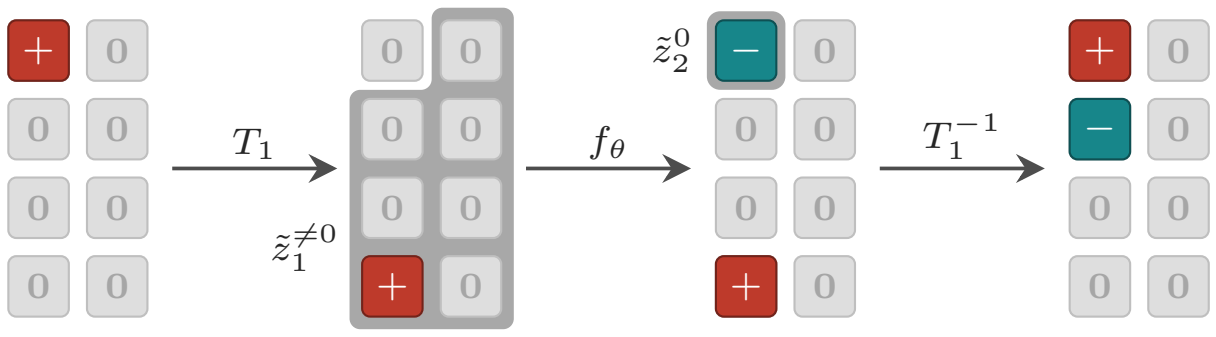

The symmetry transformation $T_l$ is essential to reduce the number of parameters of the model $g_\theta$~\cite{kohler2020equivariant,PhysRevLett.125.121601,boyda2021sampling,groupequivariant2016,sesamo}. The underlying Boltzmann action can exhibit various symmetries, such as permutations, translations and sign flips~\cite{Wynen:2018ryx}. Permutations $\mathcal{P}$ of the spatial lattice and translational shifts $\mathcal{T}$ in the time direction are given by
\begin{align}
\label{eq:space_time_symm}
    x \to \mathcal{P}_i x && \text{and} && t \to \mathcal{T}_j t = t + j \,.
\end{align}
While the time translations can always map any time slice onto $t=0$, a spatial symmetry $\mathcal{P}_i$ mapping site $x=i$ onto $x=0$ exists only if all sites are equivalent, which holds for all lattices considered in this work.
Combining the two transformations in Eq.~\eqref{eq:space_time_symm} yields
\begin{equation}
    T_l: z_{xt} \to z_{\mathcal{P}_i x, \mathcal{T}_j t} \,,
\end{equation}
with $l = N_t \cdot i + j$, $0 \le i < N_x$, and $0 \le j < N_t$, such that $T_l$ moves the site $(i,j)$ updated in layer $l$ to the origin $(x,t)=(0,0)$. These symmetry transformations leave the action invariant, i.e., $S_q[T_l \phi] = S_q[\phi] \; \forall l$.
Within the neural network, these transformations enter each layer via Eq.~\eqref{eq:coupling_symmetry}, as illustrated in Fig.~\ref{fig:symmetry_layer} for $l=1$, such that the same parameters $\theta$ can be shared across all layers.

A further symmetry of the Hubbard action is the global $\mathbb{Z}_2$ symmetry, i.e., $p_q(\phi) = p_q(-\phi)$, which, in contrast to the charge basis, is present in the spin basis for all $\mu$~\cite{Wynen:2018ryx}. To incorporate it into the generative model, we must ensure $q_\theta(\phi) = q_\theta(-\phi)$. Since $T_l$ commutes with a global sign flip, Eq.~\eqref{eq:layer_prob} shows that this is guaranteed by $n_\theta(y) = 1 - n_\theta(-y)$, for any $y \in \mathbb{D}_0^{|\Lambda| -1}$, which holds if
\begin{align}
    n_\theta(y) = \varsigma ( h_\theta(y)) && \text{with} && h_\theta(-y) = - h_\theta(y) \,,
\end{align}
where $\varsigma$ denotes the sigmoid function and $h_\theta$ is a $\mathbb{Z}_2$-equivariant network built from $\tanh$ activation functions without biases. This symmetry is enforced throughout this work.

Sampling quality is quantified by the effective sample size (ESS)~\cite{mackay2003information,PhysRevE.101.023304,Nicoli:2021inv}, where $\ESS = 1$ signals a perfect model and $\ESS \to 0$ a distribution dominated by a few configurations.
Note that the ESS measures the overlap of $q_\theta$ with the \emph{quenched} distribution only; the residual cost of the sign problem is quantified separately by $|\langle \Sigma \rangle|$ of Eq.~\eqref{eq:average_sign}.

\emph{Results}.---
We focus on the total charge, which can be expressed in terms of equal-time fermion correlators as
\begin{align}
\label{eq:charge}
\langle Q \rangle &= \sum_x \langle q_x \rangle = \sum_x \langle a^\dagger_{x,\uparrow} a_{x,\uparrow} + a^\dagger_{x,\downarrow} a_{x,\downarrow} \rangle \nonumber \\
&= \sum_x \left( 2 - \langle a_{x,\uparrow} a^\dagger_{x,\uparrow} \rangle - \langle a_{x,\downarrow} a^\dagger_{x,\downarrow} \rangle \right) \nonumber\\
&= 2 N_x - \sum_x \left( C_{x,x}^\uparrow(0) + C_{x,x}^\downarrow(0) \right) \,,
\end{align}
where
\begin{equation}
    C_{x,y}^{\uparrow\downarrow}(\tau) = \mathbb{E}_{\phi \sim p} \left[ M_{x,0;y,\tau}^{-1}[\pm 2a \phi | \tilde \kappa, \tilde \mu ] \right] \,.
\end{equation}
The charge approaches $0$ as $\mu \to -\infty$ and $2 N_x$ as $\mu \to +\infty$. 
At zero temperature, it forms a staircase of plateaus, which is smeared out by Fermi--Dirac statistics at finite $\beta$.

All results are obtained at $U=2$ and fixed temporal lattice spacing $\delta = 1/4$, so that the $\mathcal{O}(\delta^2)$ Trotter error is held constant as $\beta$ is varied. The charge is importance- and sign-reweighted using $10^6$ sampled configurations, and the quoted uncertainties are statistical only.

\begin{figure}
    \centering
    \includegraphics[width=\linewidth]{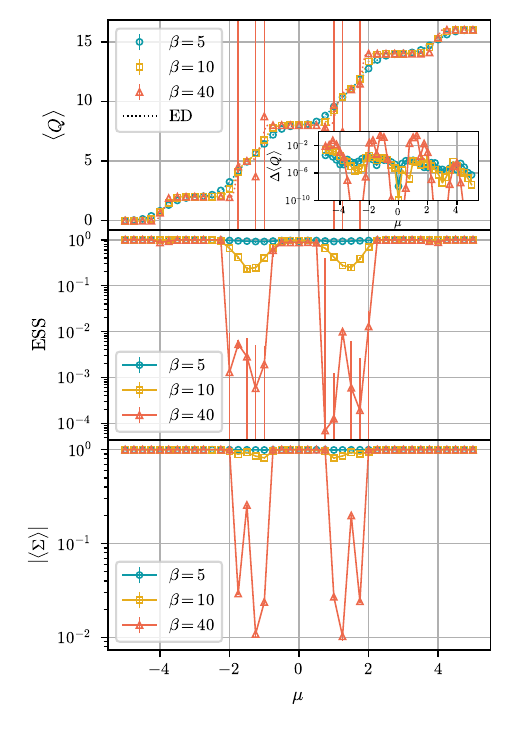}
    \caption{Charge $\langle Q \rangle$, ESS and average sign $|\langle \Sigma \rangle|$ for an eight-site hexagonal lattice at $\mu \in [ -5, 5]$, $U=2$, $\beta=5,10,40$, $N_x=8$, and $N_t=4\beta$. ED results are shown for comparison and the inset shows the relative error $\Delta \langle Q \rangle = \frac{|\langle Q \rangle - \langle Q \rangle_\mathrm{ED}|}{\langle Q \rangle_\mathrm{ED}}$.}
    \label{fig:charge_8}
\end{figure}
To validate our method, we compute the charge for $\mu \in [-5,5]$ on an eight-site hexagonal lattice, where exact diagonalization (ED) is still feasible. As shown in Fig.~\ref{fig:charge_8}, the results at $\beta=5,10$ agree well with ED, with a relative error below $10^{-3}$ over nearly the entire $\mu$ range. Both the ESS and the average sign $|\langle \Sigma \rangle|$ remain large across the full range. At $\beta = 40$, both metrics drop by up to two orders of magnitude near the plateau boundaries at $\mu \approx \pm 1.5$, which translates into large uncertainties on the charge. On the plateaus themselves, by contrast, the charge is very stable, with relative errors below $10^{-9}$.

\begin{figure}[t]
    \centering
    \includegraphics[width=\linewidth]{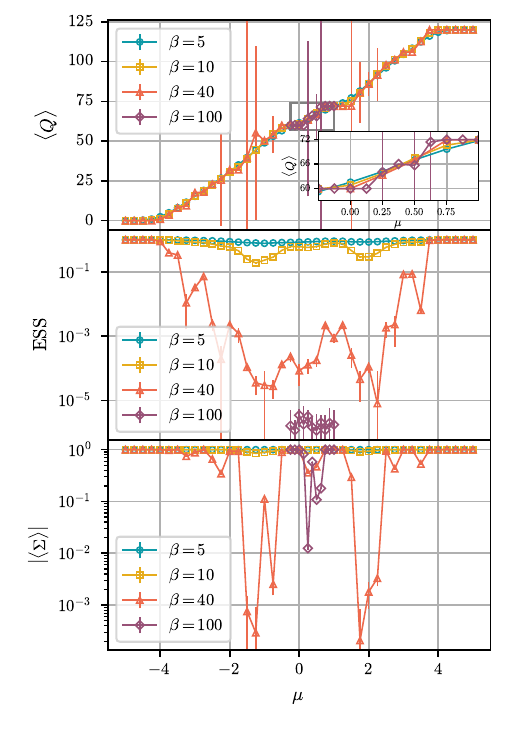}
    \caption{Charge $\langle Q \rangle$, ESS and average sign $|\langle \Sigma \rangle|$ for a C$_{60}$ fullerene at $\mu \in [ -5, 5]$, $U=2$, $\beta=5,10,40,100$, $N_x=60$, and $N_t=4\beta$. The inset shows the charge for $\mu \in [ -0.25, 1]$.}
    \label{fig:charge_60}
\end{figure}
For the C$_{60}$ fullerene, ED is no longer feasible.  As shown in Fig.~\ref{fig:charge_60}, the ESS and the average sign are again favorable for $\beta=5,10$, whereas at $\beta=40$ both drop sharply. A severe sign problem is encountered in particular at $\mu=-1.25$ and $\mu=1.75$. For $\mu \in [-0.25,1.0]$ we additionally obtain results at $\beta=100$; the inset shows how the charge progressively approaches the zero-temperature step function as $\beta$ increases. Additional results for the C$_{20}$ fullerene and a comparison between the discrete and continuous field formulation of the Hubbard model are given in Appendices~\ref{app:c20} and~\ref{app:realnvp}, respectively.

\emph{Prospects and Limitations}.---Scalability has emerged as an essential figure of merit for new sampling algorithms~\cite{abbott2023aspects,PhysRevD.104.094507,Komijani:2023Up,Bulgarelli:2024brv,Abbott2025-uy}. Normalizing flows and autoregressive samplers offer a key advantage in the embarrassingly parallel generation of i.i.d.\ configurations, but their scaling behavior has limited their application to large lattices and low temperatures. Even though our network reaches lattices with $24\,000$ spacetime sites, its scaling remains the principal bottleneck, in line with observations for generative samplers in other physics applications.
\begin{figure}
    \centering
    \includegraphics[width=\linewidth]{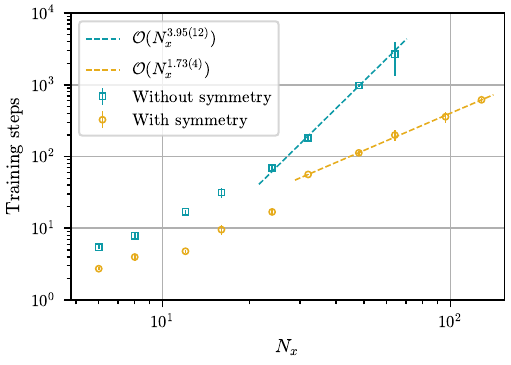}
    \caption{Number of training steps needed to reach 50\,\% ESS against different lattice extents $N_x$ at $U=2$, $\beta=2.5$, $N_t = 10$, and square lattices with $2 \times N_x/2$ sites. The last data points are fitted with a power law.}
    \label{fig:scaling_training}
\end{figure}
\begin{figure}
    \centering
    \includegraphics[width=\linewidth]{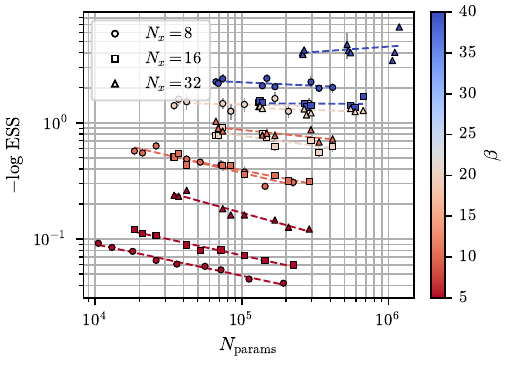}
    \caption{$-\log \ESS$ against the number of trainable parameters $\Nparams$ at $U=2$, $\beta=5,10,20,40$, $N_t = 4 \beta$, and square lattices with $2 \times N_x/2$ sites at $N_x=8,16,32$. Scaling to better ESS with $\Nparams$ vanishes at higher $\beta$.}
    \label{fig:scaling_params}
\end{figure}

To quantify this statement, we analyze two scaling behaviors: \textit{first}, the scaling of the training cost with the lattice size, and \textit{second}, how the ESS improves with the number of trainable parameters in the network.

In Fig.~\ref{fig:scaling_training}, we show the number of training steps needed to reach an ESS of 50\,\% for different lattice extents $N_x$. The baseline model does not use the symmetry-embedded layer of Eq.~\eqref{eq:coupling_symmetry} and instead employs an independent parameter set for every layer. Using the symmetry-informed model reduces the empirical scaling at large $N_x$ from $\mathcal{O}(N_x^{3.95(12)})$ to $\mathcal{O}(N_x^{1.73(4)})$. Each training step requires generating new samples and evaluating the action, giving an overall cost scaling of
\begin{align}
    \mathrm{Cost} = \big[ \underbrace{\mathcal{O}(N_x^2 N_t^2)}_{\mathrm{Sampling}} + \underbrace{\mathcal{O}(N_x^3 N_t)}_{\mathrm{Action}} \big] \cdot \underbrace{\mathcal{O}(N_x^{1.73(4)} N_t^{1.73(3)})}_{\mathrm{Training}} \,,
\end{align}
where the $N_x$ exponent of the training steps is taken from Fig.~\ref{fig:scaling_training} at fixed $N_t$, and the $N_t$ exponent from an analogous study at fixed $N_x$ with $\beta = N_t/4$. For comparison, a full sweep of DQMC updates needs $\mathcal{O}(N_x^3 N_t)$ computations which outperforms our measured cost. A further practical constraint is GPU memory, which scales as
\begin{align}
    \mathrm{Memory} = \underbrace{\mathcal{O}(N_x N_t)}_{\mathrm{Sampling}} + \underbrace{\mathcal{O}(N_x^2 N_t)}_{\mathrm{Action}} + \underbrace{\mathcal{O}(N_x N_t)}_{\mathrm{Backprop.}} \,.
\end{align}
Complementary to the training cost, we report the scaling of the converged ESS with $N_x$ in Appendix~\ref{app:ess_vs_nx}.

Figure~\ref{fig:scaling_params} shows a different type of scaling behavior: $-\log \ESS$ against the number of trainable parameters $\Nparams$, for several lattice extents $N_x$ and inverse temperatures $\beta$. Here, lower values represent a higher ESS. At low $\beta = 5$ and $N_x=32$, we find $- \log\ESS \propto \Nparams^{-0.35(3)}$, i.e., a large increase in parameter count yields only a marginal gain in ESS. Upon increasing to $\beta \geq 20$, however, this scaling disappears altogether: additional parameters no longer improve the ESS~\footnote{At $\beta = 20$, $N_x=8$ yields a lower ESS than $N_x=16$, as finite-size antiferromagnetic ordering renders its field distribution bimodal.}. This issue is not exclusive to the Hubbard model or our particular architecture, but has been observed for generative samplers in various lattice field theories~\cite{PhysRevD.104.094507,abbott2023aspects}.

\emph{Conclusion}.---In this work, we have adopted the discrete formulation of the auxiliary-field Hubbard model and constructed an autoregressive neural network that exploits the spatial permutation and temporal translation symmetries, as well as the \ztwo{} symmetry. After validating our approach against ED on an eight-site hexagonal lattice, we computed the charge as a function of chemical potential for the C$_{20}$ and C$_{60}$ fullerenes, reaching $\beta=100$ for C$_{60}$, i.e., $24\,000$ spacetime lattice sites in total. The symmetries substantially improve scalability, although the number of training steps still grows steeply as $\mathcal{O}(N_x^{1.73(4)} N_t^{1.73(3)})$. More importantly, the gain in ESS with the number of trainable parameters is small and vanishes entirely at larger $\beta$. Combined, these findings suggest that generative samplers do not currently outperform standard DQMC.

In future work, we plan to combine the generative sampler with non-equilibrium Monte Carlo updates~\cite{Bulgarelli:2024brv}. These allow the ESS to be increased systematically at a cost linear in the number of updates and could thereby overcome the parameter saturation observed above.

\emph{Acknowledgments}.---The authors thank Johann Ostmeyer and Thomas Luu for insightful discussions.
The authors gratefully acknowledge the granted access to the Marvin cluster hosted by the University of Bonn. 
Claude Opus 5, Anthropic was used to polish and reformulate text drafted by the authors, and to assist with code development. All output was reviewed and verified by the authors, who take full responsibility for the content of this work. 
This project was supported by the Deutsche Forschungsgemeinschaft (DFG, German Research Foundation) as part of the CRC 1639 NuMeriQS – project no. 511713970.

\emph{Data Availability.}---The data that support the findings of this article are openly available \cite{data}.

\bibliography{refs}

\section*{End Matter}
\appendix
\setcounter{secnumdepth}{1}

\section{Scaling of Convergence}
\label{app:ess_vs_nx}
\begin{figure}[t]
    \centering
    \includegraphics[width=\linewidth]{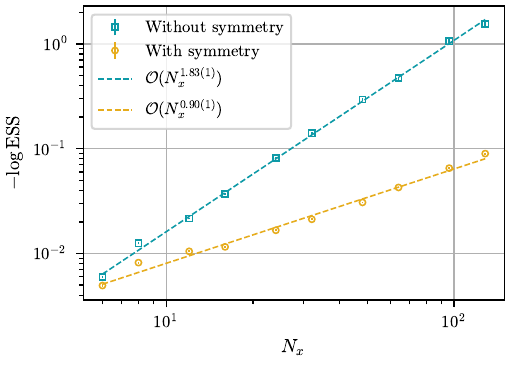}
    \caption{$-\log \ESS$ against lattice extent $N_x$ with and without the symmetry-embedded layer of Eq.~\eqref{eq:coupling_symmetry} after convergence at $U=2$, $\beta=2.5$, and $N_t = 10$. Dashed lines are power-law fits.}
    \label{fig:ess_vs_nx}
\end{figure}
While in the main part we investigated the training time to reach a fixed ESS, we can also study the scaling of the ESS after convergence. In Fig.~\ref{fig:ess_vs_nx}, we plot $-\log \mathrm{ESS}$ against different $N_x$ with and without using the symmetry-embedded layer of Eq.~\eqref{eq:coupling_symmetry} where lower values represent a higher ESS. Without symmetries, $- \log \mathrm{ESS}$ is proportional to $N_x^{1.83(1)}$, while with symmetries, only to $N_x^{0.90(1)}$, quantifying a better scaling towards larger volumes.

\section{Charge of C$_{20}$}
\label{app:c20}
\begin{figure}[t]
    \centering
    \includegraphics[width=\linewidth]{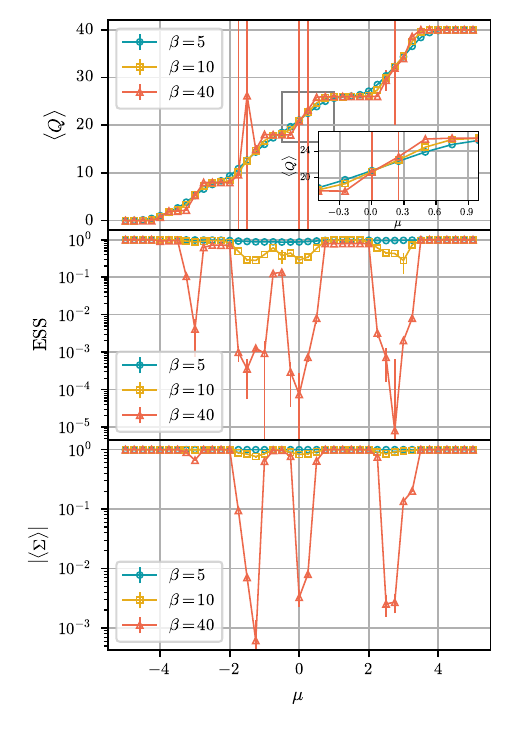}
    \caption{Charge $\langle Q \rangle$, ESS and average sign $|\langle \Sigma \rangle|$ for a C$_{20}$ fullerene at $\mu \in [ -5, 5]$, $U=2$, $\beta=5,10,40$, $N_x=20$, and $N_t=4\beta$. The inset shows the charge for $\mu \in [ -0.5, 1]$.}
    \label{fig:charge_20}
\end{figure}
While in the main part of this work we looked at the charge observable for an eight-site hexagonal lattice and the C$_{60}$ molecule, we also include our results for a smaller C$_{20}$ molecule in Fig.~\ref{fig:charge_20}.

\section{Discrete vs. Continuous Formulation}
\label{app:realnvp}
\begin{figure}[t]
    \centering
    \includegraphics[width=\linewidth]{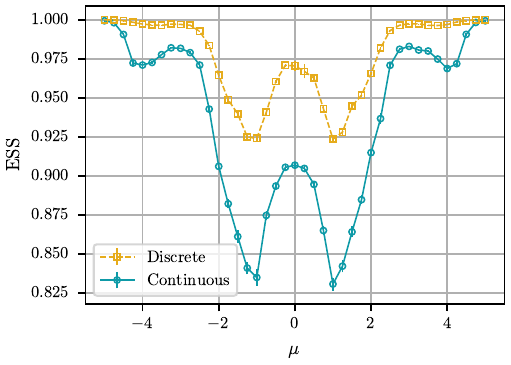}
    \caption{ESS against chemical potential $\mu$ for the eight-site hexagonal lattice, comparing the discrete Bernoulli sampler of this work with a continuous RealNVP flow~\cite{realnvp} with the same symmetries and comparable size at $U=2$, $\beta=5$, $N_x=8$, and $N_t = 20$.}
    \label{fig:realnvp_ess}
\end{figure}
To check that the discrete formulation of the Hubbard model gives better results when training on the Boltzmann distribution, we look at the ESS for different chemical potentials $\mu \in [-5, 5]$ on an eight-site hexagonal lattice. While the discrete model was already defined in the main part of this letter, the continuous model uses a RealNVP flow~\cite{realnvp} with the same symmetries and a comparable number of parameters. In Fig.~\ref{fig:realnvp_ess}, the ESS of the discrete model is greater for all $\mu$ suggesting to be the model of choice.

\end{document}